\documentclass[manuscript]{acmart}

\AtBeginDocument{%
  }

\begin{document}

\title["Why We Stop, Though We Love?"]{"Why We Stop, Though We Love": Understanding Hobby Engagement to Inform Supportive System Design}

\author{Iftekharul Abedeen}
\authornote{Corresponding authors.}
\authornote{These authors contributed equally to this research.}
\orcid{0009-0003-7986-5954}
\affiliation{%
  \institution{United International University}
  \department{Department of Computer Science and Engineering}
  \city{Dhaka}
  \country{Bangladesh}
}
\email{iftekharul@cse.uiu.ac.bd}

\author{Mohammad Abu Obaida Mullick}
\authornotemark[1]
\authornotemark[2]
\orcid{0009-0002-8857-553X}
\affiliation{%
  \institution{United International University}
  \department{Department of Computer Science and Engineering}
  \city{Dhaka}
  \country{Bangladesh}
}
\email{mmullick212057@bscse.uiu.ac.bd}

\author{Sama Binte Sharif}
\orcid{0009-0009-0128-5152}
\affiliation{%
  \institution{United International University}
  \department{Department of Computer Science and Engineering}
  \city{Dhaka}
  \country{Bangladesh}
}

\author{Sanjida Jannat Anannaya}
\orcid{0009-0000-4207-3361}
\affiliation{%
  \institution{United International University}
  \department{Department of Computer Science and Engineering}
  \city{Dhaka}
  \country{Bangladesh}
}

\author{Jannatun Noor Mukta}
\orcid{0000-0001-9669-151X}
\affiliation{%
  \institution{United International University}
  \department{Department of Computer Science and Engineering}
  \city{Dhaka}
  \country{Bangladesh}
}

\renewcommand{\shortauthors}{Abedeen and Mullick et al.}

\begin{abstract}
Hobbies support creativity, identity, and well-being, yet young adults increasingly disengage due to work pressures, social distractions, and access barriers. Despite interest in maintaining or exploring hobbies, many face challenges that lead to reduced participation and negative emotional impacts. This paper examined how young adults perceive hobbies, navigate barriers, and strategize re-engagement. We conducted semi-structured interviews with 24 participants and three focus groups (6–7 participants each), capturing diverse experiences and motivations. Our findings revealed patterns in how individuals sustain, abandon, and revisit hobbies, highlighting opportunities for systems that promote engagement. We contributed (1) an understanding of hobby practices among young adults, (2) strategies for supporting re-engagement and commitment, and (3) design guidelines for a context-aware mobile application to help users discover, sustain, or reconnect with hobbies. This work contributed to HCI by offering insights into mental well-being and leisure support systems by emphasizing the role of hobbies in enriching everyday life.
\end{abstract}



\maketitle

\section{Introduction}

Engaging in hobbies can be considered a key aspect of personal well-being. Several prior studies show that hobby participation can enhance mental health by reducing stress, anxiety, and symptoms of depression \cite{Mak2023NatMed, Bone2023JECH}. Hobbies that involve physical activity, such as sports, hiking, and traveling, not only contribute to improved mental well-being but also promote physical health, fostering overall wellness \cite{noetel2024effect, Kokandakar2025YouthSociety, harvard2024}. This dual benefit can lead to a greater sense of accomplishment, satisfaction, and increased productivity in daily life. Furthermore, individuals often view their hobbies as integral to their identity and self-expression, reinforcing the personal significance of these activities \cite{keyes_arts_crafts_2024}. Hobbies that involve collaboration, such as team sports, band or music groups, book clubs, and volunteering for community projects, can enhance one's social life and induce a sense of belonging  \cite{vitkovic2024impact, koehler2023motivation, Belong}. Hobby participation can play a vital role in supporting both individual and societal health outcomes \cite{Timonen2021}.

Despite the benefits of choosing hobbies as a leisure activity, the lack of barriers in access to social media and other content platforms can lead to overuse and reduce the quality and overall enjoyment of leisure time \cite{sharkey2024homebound}. Several studies have shown that dark patterns in the use of online platforms can act as a detriment to one's mental state \cite{nie2025algorithmic, Hilton2023}. The recent report "American Time Use Survey, 2024 Results" by the U.S. Department of Labor \cite{ATUS_2025} shows that there is a notable decline in hobby engagement, with average daily time spent on leisure and sports activities dropping from 5.36 hours in the late teens to 4.67 hours in the early twenties. This is catalyzed by a number of factors, such as new responsibilities, growing workload, and other environmental factors, reflecting what leisure studies scholars call the ‘time squeeze’ in early adulthood \cite{Zawadzki2023}. Detachment from hobbies, along with excessive workload, can induce a sense of loss of identity, depression, and in extreme cases even loss of life \cite{Wickham2023}.

The introduction of personal mobile devices has intensified reliance on digital tools for managing daily life \cite{poulova2019use}, with individuals increasingly using to-do lists and calendar applications to organize tasks and maintain routines \cite{kejriwal2020review, todo}. Personal Informatics (PI) systems further support self-reflection, enabling users to assess past behaviors, identify inefficiencies, and adjust plans to enhance productivity, health, and well-being \cite{PI, PI2}. Research indicates such systems can foster sustainable behavioral change \cite{30, 60, 77}. However, despite their utility in task and time management, conventional PI tools are predominantly productivity-oriented, emphasizing future planning and task completion \cite{activity, fellmann2020towards}. This can limit their effectiveness in supporting meaningful leisure engagement, which often requires spontaneity, emotional alignment, and reflection, qualities poorly accommodated by rigid, maintenance-intensive interfaces \cite{gellmers2023digital, forouzan2020leisure}. Many to-do applications demand extensive upfront input and sustained effort \cite{todo}, creating friction that discourages use for informal or mood-driven activities like hobbies \cite{search9digital2023}. Consequently, users prioritize urgent work tasks, frequently neglecting and under-documenting leisure time \cite{search3time2024, search10workplace2020}. As a result, these tools contribute little to intentional or restorative leisure, increasing risks of burnout and disengagement from personally fulfilling activities \cite{search1digital2023}. Current PI systems have a gap in designing an adaptive, user-centered design to support balanced, reflective leisure practices.

Building on existing research examining the role of hobbies in individuals’ lives and the perceived value of time spent in leisure activities, this study seeks to extend prior inquiries by exploring the factors that lead individuals to disengage from hobbies in favor of more demanding, productivity-oriented lifestyles. We evaluate different definitions of a hobby and how they align with the perception of hobbies among young adults. We investigate the personal and social dimensions of hobby participation, focusing on how shifts in lifestyle affect both the enjoyment derived from leisure and individuals’ emotional connection to their hobbies. Additionally, we examine whether individuals experience a sense of loss or nostalgia for discontinued hobbies and remain open to adopting new ones despite prolonged disengagement.

Furthermore, the study aims to identify key factors that may facilitate the reintegration of hobbies into daily life, to enhance both engagement and subjective well-being. By understanding the barriers to hobby participation and the conditions that support meaningful leisure experiences, this research contributes to a deeper understanding of the evolving relationship between leisure, productivity, and quality of life in contemporary society. Finally, we provide a design guideline for an application that helps people reconnect with, enjoy, and may even discover new hobbies within their busy schedules in a sustainable manner.
To address these aspects, we ask three research questions.
\begin{itemize}
    \item \textbf{RQ1 - Perception:} How do people perceive hobbies as a contributing factor to their work-life balance?
    \item \textbf{RQ2 - Engagement:} What initiative do people take to engage in their hobbies?
    \item \textbf{RQ3 - Design Implications:} What would it take for a PI system to promote hobby engagement?
\end{itemize}

To address these research questions, we employed a combination of semi-structured interviews (N = 24) and three focus groups (each with 6-7 participants) to understand both unaltered personal views and obstacles, as well as detailed perspectives shaped through collaboration and dialogue in a social setting. The interviews provided insight into the hobbies of young adults, as well as their strategies for coping with a changing lifestyle. It also enabled us to gather system requirements for a conceptual context-aware system, supporting hobby engagement through the use of a mobile application. This system design, along with a Figma mockup for visualization, was evaluated by the focus groups at the closing session, following a collaborative discussion that provided valuable insights into their views on hobbies and their multifaceted value in personal and social life, as well as key factors that influence the likelihood of retention.
The contributions of this study are:
\begin{itemize}
    \item We provide a detailed and nuanced understanding of how young adults perceive hobbies to extend the understanding of their implications on their personal lives and well-being.
    \item We identify the obstacles individuals encounter with a changing lifestyle and how it impacts hobby retention.
    \item We explore ways young adults cope with the reduction in hobby engagement and strategies they take to maintain connection.
    \item Finally, based on the findings, we propose guidelines on a supportive system design to promote hobby retention, re-engagement, and exploration of new ones.
\end{itemize}

\section{Literature Review} 
\subsection{Perceptions of Hobbies and Leisure Activities}
Perceptions of hobbies vary widely across cultural and socioeconomic contexts. In individualistic cultures, hobbies are often seen as expressions of identity and sources of personal fulfillment, whereas in collectivist settings they may be viewed as less essential or even indulgent \cite{isoahola2023leisure, walker_culture_leisure}. Socioeconomic factors further shape access and attitudes. Leisure is frequently experienced as a privilege rather than a right, particularly among individuals with limited time or resources or other priorities \cite{stevens2022poverty, lee2022gender, karchynskaya2024barriers}. People engage in hobbies for diverse reasons, including relaxation, skill development, self-expression, family histories \cite{moore2021motivates}, and social connection \cite{pressman2009enjoyable}. The same activity can carry different meanings depending on the individual’s level of involvement and perceived seriousness \cite{li2021influence}.

Engaging in leisure has been linked to significant psychological and physiological benefits. Pressman et al. found that frequent participation in enjoyable activities correlates with lower stress, improved mood, and better cardiovascular health \cite{pressman2009enjoyable}. Similarly, Li et al. demonstrated that deeper involvement in leisure enhances relaxation and life satisfaction by mitigating daily stress \cite{li2021influence} as well as a buffer against burnout by fostering emotional regulation and positive social interaction \cite{lagunescordoba2022better}. Individuals’ prioritization of hobbies depends on their perception of leisure as either valuable or wasteful. When leisure is seen as unproductive, enjoyment decreases and engagement declines \cite{tonietto2021wasteful}. Conversely, when tied to personal growth, recovery, or identity, people sustain hobbies even under time pressure \cite{kelly2020leisure}.

\subsection{Strategies for Hobby Engagement and Participation}
Sustaining hobby engagement often relies on effective personal strategies and supportive environmental conditions. Key approaches include setting achievable goals, structuring time intentionally, and acknowledging incremental improvement that helps maintain motivation \cite{Tipsj2025}. Social involvement, such as joining clubs, online communities, or engaging with hobby partners, enhances accountability and fosters a sense of belonging \cite{Inspire2024}. According to Self-Determination Theory, intrinsic motivation—driven by autonomy, competence, and relatedness is critical for long-term engagement \cite{Ryan2000}. Complementary techniques like gamification, habit tracking, and introducing novelty or challenges further reinforce commitment by increasing enjoyment and perceived mastery \cite{RealityPathing2024}.

External factors also play a decisive role in hobby participation. Time availability, access to resources, and social support significantly shape one’s ability to initiate leisure activities. For example, caregiving responsibilities can reduce opportunities for sports engagement \cite{Rheinberg2011}, while financial and material access determine feasibility, particularly for resource-intensive hobbies \cite{Stebbins2007}. Environmental constraints such as limited tools, space, and community support hinder participation \cite{yang2012home}. 

Supportive relationships, where family or friends participate or encourage involvement, strongly predict continued engagement \cite{Iwasaki2007}. Digital communities further enhance emotional investment by providing social presence and shared identity, reinforcing long-term participation \cite{StudyDigitalHealthCommunity2023}. Notification alerts in hobby apps boost engagement by sending timely, personalized reminders, prompting users to interact more frequently \cite{Bell2023}. Notably, group-based hobbies yield distinct benefits: they are linked to lower dementia risk in older adults \cite{JAGES2023} and better mental health outcomes in youth compared to solitary activities \cite{Khan2023}. While team hobbies may involve higher coordination costs \cite{Rheinberg2011}, they foster stronger social connectedness and emotional well-being than individual pursuits \cite{Badicu2016}, despite occasional associations with riskier behaviors \cite{MDPI2019}.

\subsection{Personal Informatics (PI) and Context-Aware Support Systems}
PI refers to systems that allow individuals to collect, monitor, and reflect on personal data for self-knowledge and behavior change. Consolvo et al. \cite{consolvo2008activity} analysed how fitness trackers support healthier choices, while Rooksby et al. \cite{rooksby2014personal} found that hobby-tracking tools help users optimize leisure time. Epstein et al. \cite{epstein2016taming} showed that data visualizations enhance self-awareness by encouraging reflection on daily activities.

Context-aware systems extend PI by adapting to users’ routines, preferences, and environments. Dey et al\cite{dey2001understanding} highlighted the role of sensors and location data in anticipating needs, while Froehlich et al.\cite{froehlich2007ubifit} demonstrated this in UbiFit Garden, which adjusted prompts based on activity patterns. Researchers found similar benefits in smart homes \cite{gustafsson2007smart}, and Patel et al.\cite{patel2015wearable} argued that wearables act best as facilitators rather than drivers of behavior.

Integrating PI into everyday life, however, raises challenges. Li et al. \cite{li2011reflecting} noted that excessive data can overwhelm users, and Consolvo et al. \cite{consolvo2009designing} emphasised the tension between automation and user control. Privacy and trust \cite{patel2015wearable} continue to be key concerns when handling sensitive personal data, with further details on privacy issues provided in Section \ref{security}. To address this, blending automated data collection with opportunities for reflection has been suggested \cite{li2010stage}. Customizable dashboards and summaries have also been shown to enhance sustained engagement \cite{epstein2016taming}. Balancing automation with reflection further supports more meaningful interactions and long-term habit support \cite{rooksby2014personal}.

\section{Methods}
The following section outlines the research design and methodological structure for interviews and focus groups, including ethical considerations, as well as the data analysis approach.
\subsection{Research Design}
This study used interviews and focus groups for a two-step research design to understand individual and collective perceptions regarding hobbies. Participants were recruited based on an initial survey distributed to the target age group of 20-26 among university students. The interview facilitated the collection of detailed personal views and a nuanced understanding of preferences and perceptions. It helped us investigate what people consider hobbies and compare their views with Gelber's definition of a hobby \cite{Gelber1999}. The interviews also helped us evaluate and plan a Figma mockup, which later assisted in expressing the research topic to participants during focus group sessions.
On the other hand, the focus groups helped us re-evaluate the findings of the interviews and gather a more diverse set of views in collaborative and dynamic group discussions. Both a subset of participants and discussion topics were shared between the interviews and focus groups to ensure consistency in the process.

\begin{figure}[ht]
    \centering
    \includegraphics[width=1\linewidth]{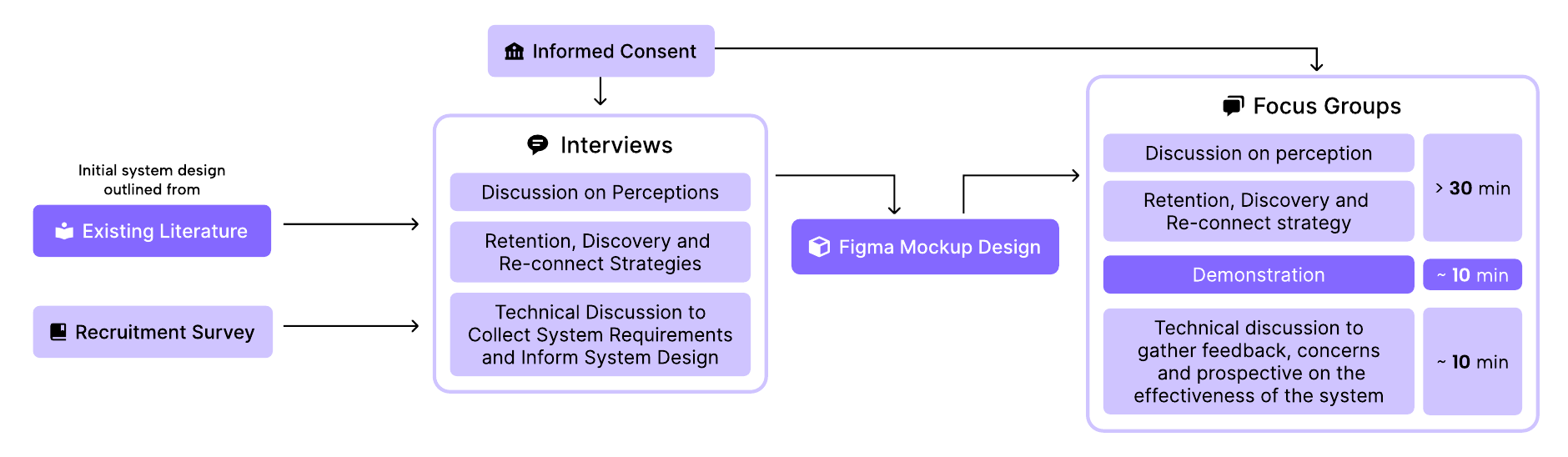}
    \caption{Depiction of the study method}
    \Description{The process to understand hobby engagement began with a Recruitment Survey and a preliminary Initial System Design based on Existing Literature. This was followed by a series of Interviews where participants discussed their perceptions, retention strategies, and provided technical input for the system design. These insights were then used to create a Figma Mockup Design. Finally, Focus Groups were conducted to gather feedback on the design through a discussion, a demonstration, and a final technical session to evaluate the system's effectiveness.}
    \label{fig:placeholder}
\end{figure}

\textbf{Interviews:} In the first stage, a semi-structured interview was conducted among 24 individuals. The interviews were taken individually, each lasting around 30 minutes. Initially, the participants were asked about their daily activities and what they did in their leisure time. The participants were asked to define "Hobbies" and which of their leisure activities they would classify as hobbies and why. 
Following a formal definition, the responders were asked about how they manage their work schedules, their attitude toward hobbies, and their rate of engagement. Moreover, the interviewees were asked about how they prioritize their daily activities and if they feel like they give enough emphasis on hobbies during this process. They were also asked, despite the rate of engagement, what their perception is of the importance of hobbies in one's life in a detailed manner. In the final phase, participants were asked to recommend a mobile app that they could use to increase their engagement rate with their hobbies and what features they would like from that system. This informed us of the user requirements for the system design \ref{sys-design}. All interviews were conducted via Google Meet and the session records were transcribed.

\textbf{Focus Groups:} In the second phase of the study, three focus groups were conducted to explore how discussion settings influence participants’ expression and elaboration of ideas, lasting 40 minutes to an hour. Some participants were intentionally included in both the earlier individual interviews and the focus groups. This overlap was purposeful, as it allowed us to examine whether and how participants’ responses evolved when transitioning from a private interview setting to a group discussion context. To ensure balanced participation and prevent dominant voices from overshadowing others, a structured approach was used. Before each discussion topic, participants were asked to individually write down key thoughts or insights in response to a structured prompt on paper before opening the floor for broader group dialogue. This facilitated everyone sharing what they had noted on the paper.

The focus groups were organized based on both hobby engagement frequency and participant preference for group composition. The first group consisted of participants who regularly engage in hobbies, with a mixed-gender composition to explore diverse interactions. The second and third groups included participants who engage in hobbies occasionally or have become detached from them. These were single-gender groups, one for boys and one for girls. This structure was informed by feedback collected during recruitment, where several participants expressed a preference for same-gender settings when discussing personal routines and lifestyle choices, citing greater comfort and openness. By including both mixed and gender-separated groups, we were able to compare dynamics across different social contexts and assess a wider range of interaction patterns. 

Each session began with a standardized icebreaker led by the facilitator, during which participants introduced themselves. Following this, participants discussed their daily routines, including aspects they enjoyed or found challenging, which served both to build comfort and to provide contextual insight into their lifestyles. 
After the introductory discussion, the facilitator introduced a series of structured prompts designed to stimulate group interaction. Discussions were guided such that the facilitator transitioned to the next topic only when the conversation naturally concluded or veered off-topic, ensuring focus while preserving organic dialogue. All sessions were audio-recorded with prior informed consent. This multi-stage, mixed-format approach enabled us to capture both individual reflections and collective insights, revealing nuanced perspectives that might not emerge in purely individual or unstructured settings. 

\textbf{Technical Session:} In the final part of the focus groups, we moved to a technical session to address RQ3. The participants were briefed on the idea of a context-aware mobile app aimed to increase hobby engagement, and consequently, a non-functional Figma mock-up was shown to them to easily visualize the workflow and interaction process. This was designed based on the feedback from the initial interviews. The participants were allowed to ask about any part of the workflow, design choices, and concerns during the demonstrations. Once all questions were clarified, the participants rated different aspects of the system on a Google form. In the concluding part, the groups were asked to brainstorm any aspect they would like to be improved, have concerns, or factors that may have unintended implications. 

\subsection{Participants}
According to the "American Time Use Survey, 2024 Results" \cite{ATUS_2025}, young adults in their twenties spend noticeably less time on leisure compared to those in their late teens. This decline is particularly evident in traditional hobbies such as reading, games, and sports, and represents the largest behavioral change among all consecutive age groups. At the same time, socializing and communication activities in this age group increase slightly, from 0.59 to 0.65 hours per day, which may reflect a shift toward greater use of social media over traditional leisure activities \cite{twenge2018decreases}. This transition makes the 20–26 age range particularly relevant for our investigation into promoting hobby engagement, as it represents a critical stage where declines in hobby participation become evident.

To better understand this trend, we conducted an initial survey among peers and close contacts within a university campus environment. The survey examined participants’ attitudes, habits, and motivations related to hobbies and leisure, enabling us to identify individuals who value hobbies as part of their personal identity, regardless of their current engagement level. From this process, we selected 24 individuals with diverse hobby interests and varying levels of technical expertise. Their input informed the development of the first draft of a mobile application prototype designed in Figma. The recruited participants included 14 males and 10 females between 22 and 26 years old, with a mean age of 24.

Building on these findings, we organized three focus groups to explore engagement patterns in greater depth. Participants were recruited following a similar strategy but grouped according to their rate of hobby involvement. The first group consisted of individuals who maintained consistent engagement (daily or weekly) with their hobbies. This mixed-gender group, with a mean age of 23.7, was designed to capture potential gender-based dynamics and interactions \cite{mcilroy2025exploring, adler2019focus}. The remaining two focus groups consisted of participants who had partially or fully disengaged from hobby activities. These groups were organized by gender according to participant preference, helping to create a more comfortable environment and encouraging open discussion \cite{greenfield2013qualitative, segar2017using}. Each of these groups included six participants, with mean ages of 23.5 for the male group and 23.0 for the female group. There was an overlap of 4 participants between individual interviews and focus groups in order to understand if the grouped settings changed personal views.

\begin{table}[ht]
\caption{Summary of group demographics with characteristics}
\label{fg-demo}
\centering
\begin{tabular}{ccccc}
\toprule
\textbf{Methods} & \textbf{No. of Participant} & \textbf{Gender composition} & \textbf{Avg. age} & \textbf{Characteristics} \\
\midrule
Interview & 24 & 58\% males, 42\% females & 23.96 yrs & One-to-One Semi-Structured Interview\\

Focus Group 1 & 7 & 71\% males, 29\% females & 23.7 yrs & Frequently engages with Hobbies\\
Focus Group 2 & 6 & 100\% males & 23.5 yrs & Infrequent or Detached Performers\\
Focus Group 3 & 6 & 100\% females & 23.0 yrs & Infrequent or Detached Performers\\
\midrule

Total & 43 & 58\% males, 42\% females & 23.72 yrs & -\\
\bottomrule
\end{tabular}
\end{table}

\subsection{Ethical Considerations}
The study was reviewed and approved by the Institutional Research Ethics Board (IREB) in accordance with established ethical guidelines prior to the initiation of data collection. All procedures adhered to the IREB’s requirements for research involving human participants. 
All participants were 18 years of age or older and thus legally considered adults under local regulations. Informed consent was obtained from each participant before their involvement in the study. Before each session, participants were provided with a clear briefing on the study’s purpose, potential risks, data collection methods, and how their information would be processed and stored. They were explicitly informed of their right to withdraw from the study at any time without penalty or consequence, and this right was reiterated at the beginning of every interview and focus group session. 

Data collection was conducted through a combination of in-person meetings and virtual sessions via Google Meet. All sessions were audio-recorded with the participants’ prior consent. Recordings were permanently deleted by the research team upon completion of transcription. To ensure confidentiality, pseudonyms were assigned to all participants during transcription. 

\subsection{Data Analysis}
We analyzed the data generated from the semi-structured interviews and focus groups using thematic analysis \cite{Braun_2006}. All sessions had audio records, which were transcribed by the authors and translated into English. To begin, all interview transcripts were read several times to develop a deep understanding of the content. One author then carried out inductive coding and generated an initial set of codes. A second author reviewed the draft codebook, highlighting any disagreements with the existing codes and suggesting additional ones. These were reconciled into a finalized set of codes like, "Family-supported Hobbies", "Self-Identity", "Passive Interaction", "Privacy Concerns", etc. Finally, the codes were examined to identify broader subthemes and recurring patterns within the themes.

\subsection{System Design}\label{sys-design}
Prior works such as RecFit \cite{he2014recfit}, PassionPulse \cite{yadav2025passionpulse}, and hybrid leisure recommenders \cite{veres2022hybrid} demonstrate the potential of AI for activity personalization but lack integration of a real-time PI system. Similarly, commercial tools like Qloo \cite{qloo2020} and Microsoft Copilot \cite{microsoft2025copilot} offer recommendation capabilities yet remain either enterprise-driven or prompt-based, without structured context awareness. Our proposed system combines daily schedules, environmental context, and hobby performance history to deliver adaptive, user-centric recommendations. This fills a critical gap between fragmented hobby-support tools and broader well-being platforms.

The preliminary ideation phase of this research study led to two potential solutions. The first ideation was to develop an AI-powered task management tool that is aware of users' surrounding context and infuses a sense of fun and unpredictability into their work, and facilitates cognitive engagement by alleviating the inherent anticipation of sequential events or tasks. The second concept was to integrate suggestions for the hobbies of users to perform in their free time, improving their well-being, which can help users reduce stress and monotony, making their daily tasks more interesting and enjoyable. This acted as the baseline for discussion with the participants in the interviews. The discussion for a system that can promote hobbies was conducted at the end of the interview sessions for 24 individuals. This allowed participants to form their views and identify their priorities through prior discussion, leading to a more informed and comprehensive analysis. 

Participants were asked about several key aspects to inform the design of the system, including:
\begin{itemize}
    \item Their preferred method of accessing the system (e.g., mobile app, web platform, wearable device).
    \item Desired modes of interaction for input (e.g., voice, text, gestures) and output (e.g., notifications, widgets, summaries).
    \item The frequency and timing of interactions they considered appropriate throughout the day.
    \item How the system should adapt to their personal routines, availability, and changing contexts.
    \item The level of proactiveness and frequency they desired in reminders and prompts for hobby engagement.
    \item Their preferred approach to reviewing progress, including the format, content, and timing of feedback (e.g., daily summaries, reflection prompts, visual dashboards).
\end{itemize}

\begin{figure*}[ht]
    \centering
    \includegraphics[width=1\linewidth]{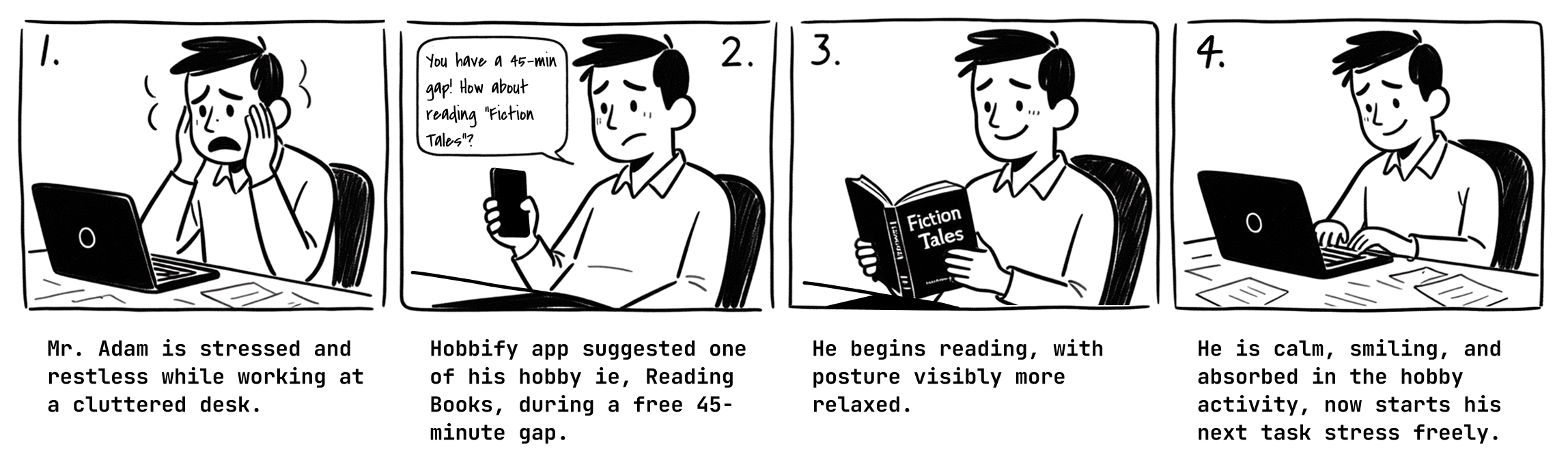}
    \caption{The storyboard illustrating the transition from stress to relaxation: (1) the user feels overwhelmed with work, (2) the app suggests using a free time gap for a hobby, (3) the user engages in reading, and (4) the user feels calm and happy.}
    \Description{The storyboard illustrates how the Hobbify app facilitates stress relief through personalized hobby suggestions. In the first panel, Mr. Adam appears stressed and restless while working at a cluttered desk. The second panel shows the app detecting a 45-minute free gap and recommending one of his hobbies, reading Fiction Tales. In the third panel, he begins reading with a more relaxed posture and facial expression, indicating a shift toward calmness. Finally, the fourth panel depicts him returning to work smiling and composed, suggesting that engaging in the recommended hobby helps reduce stress and restore focus.}
    \label{storyboard}
\end{figure*}

\begin{figure*}[ht]
    \centering
    \includegraphics[width=1\linewidth]{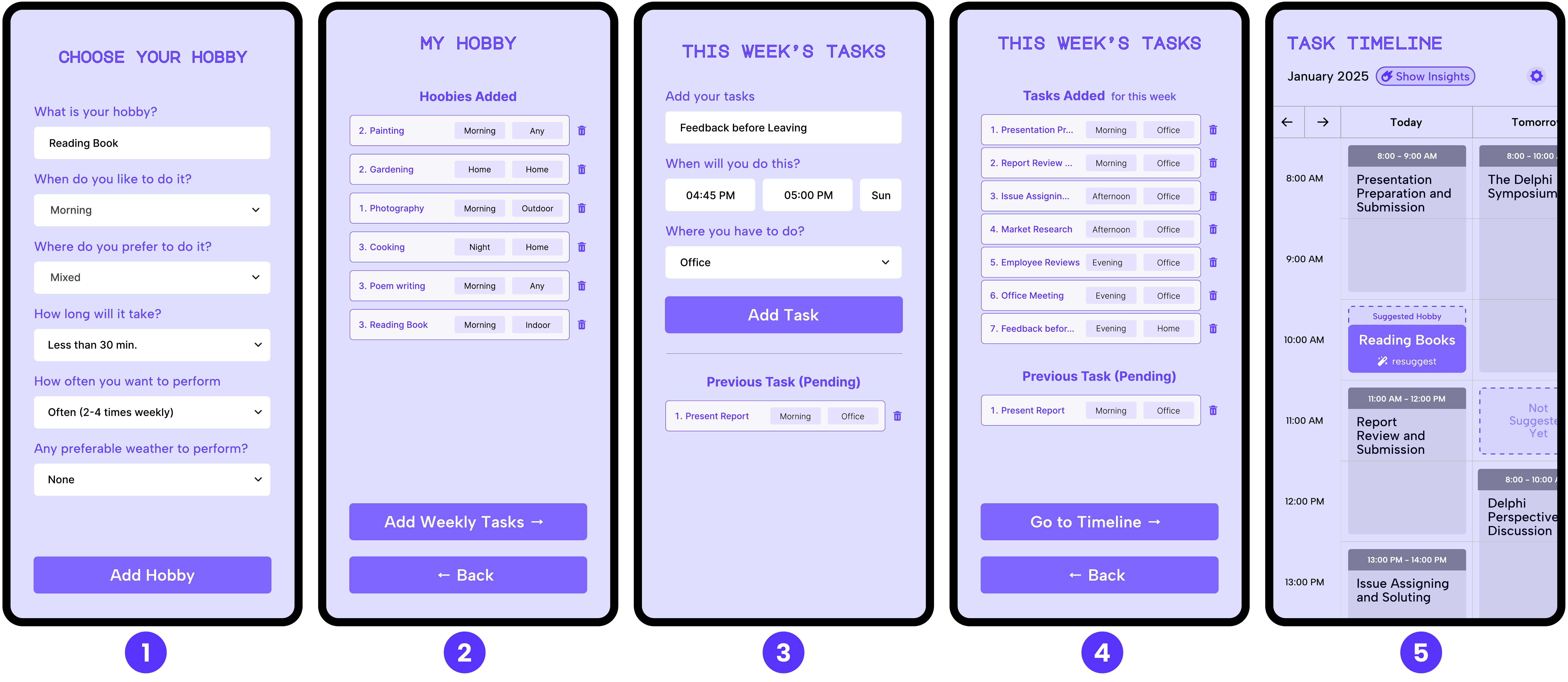}
    \Description{Hobbify's Proposed Prototype 1–5 showcasing: (1) Hobby selection interface and setting preferred conditions for hobbies, (2) Comprehensive Hobby List Management, (3) Weekly task input screen, (4) Detailed Task List Management, and (5) The task timeline suggesting a hobby in the user's free slot.}
    \caption{Hobbify's Proposed Prototype 1–5 showcasing: (1) Hobby selection interface and setting preferred conditions for hobbies, (2) Comprehensive Hobby List Management, (3) Weekly task input screen, (4) Detailed Task List Management, and (5) The task timeline suggesting a hobby in the user's free slot.}
    \label{ui}
\end{figure*}

\begin{figure*}[ht]
    \centering
    \includegraphics[width=0.95\textwidth]{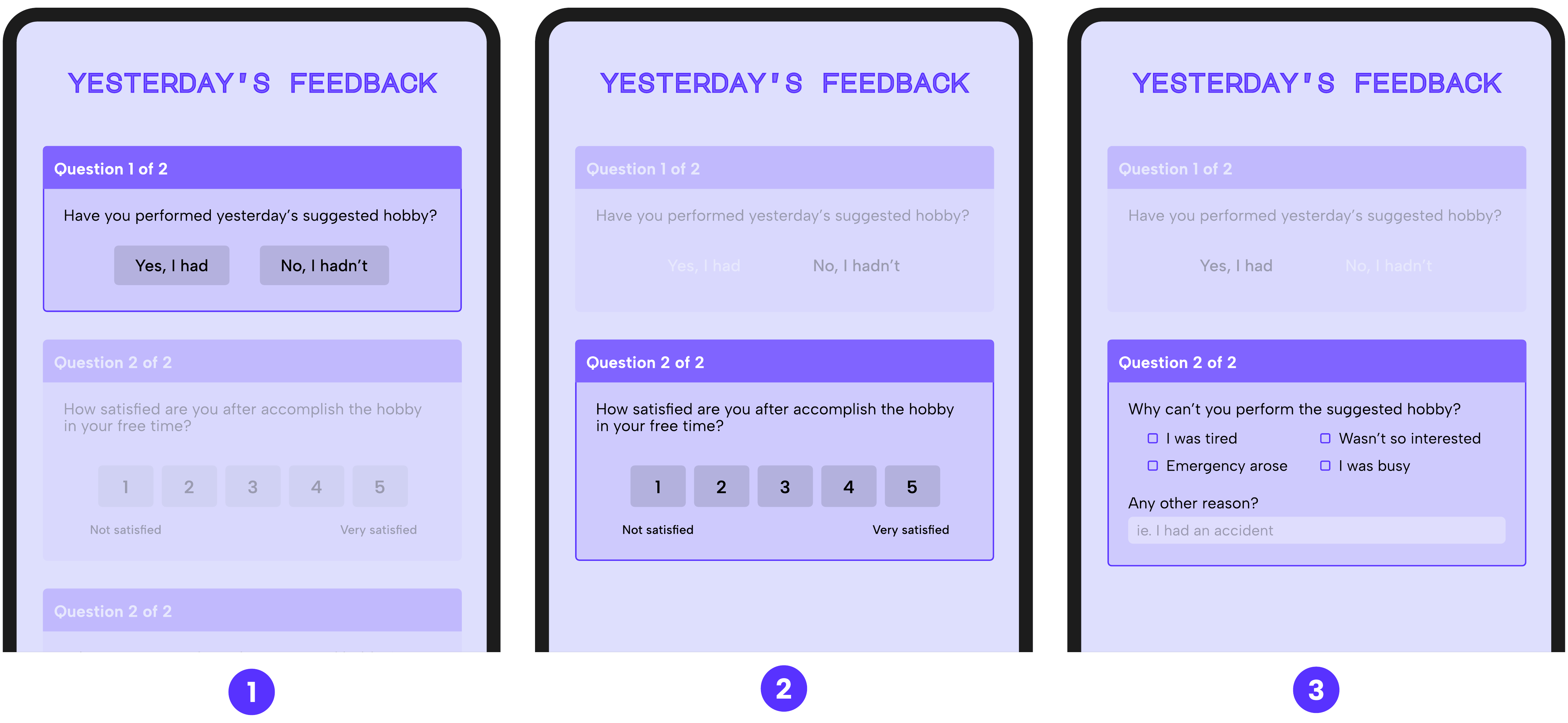}
    \Description{Hobbify’s Feedback Prototype 1–3 showcasing: (1) Daily feedback screen prompting users to confirm if they completed the suggested hobby, (2) Satisfaction rating interface for completed hobbies, and (3) Reason selection screen for skipped hobbies, including predefined options and a custom input field.}
    \caption{Hobbify’s Feedback Prototype 1–3 showcasing: (1) Daily feedback screen prompting users to confirm if they completed the suggested hobby, (2) Satisfaction rating interface for completed hobbies, and (3) Reason selection screen for skipped hobbies, including predefined options and a custom input field.}
    \label{report}
\end{figure*}

These questions allowed for the collection of requirements, and later, the system design was adjusted to reflect the user needs. To reevaluate the system design, a set of Figma frames was developed for user input, visualization of daily routines, adjustment of hobby time, activity notifications, review of past activities, and tracking of progress, as shown in the Figures. \ref{ui} and \ref{report}. Transitions were added for a non-functional interactive prototype in the later stages, for users to easily understand the workflow and overall structure of the system.

The system was presented to the focus group members to further evaluate it and gather their feedback, along with storyboards as shown in Fig.\ref{storyboard} to better inform the participants about the intended workflow. This multi-step process provided a better understanding of what a user may or may not want from such a system, enabling us to propose a framework related to this workflow.

The app features an interface that allows users to specify the preferred conditions for each hobby, such as "which," "when," and "where" the hobby is best performed. All the hobby defined by the user is shown in a list for users to select and manage their interests. Users are required to input their weekly tasks, which are displayed in a task list, along with any unfinished tasks from previous days.
The tasks are organized in a timeline, where the day's schedule is presented. During breaks, the users are offered one of the hobbies they have defined on the first page, along with relevant things they can do during that time to help get started. If no hobbies from the list on the second page fit in that slot, the system suggests some new activity that the user may like based on the ones defined by the user, allowing users to explore new hobbies. All the suggestions made here are offered based on the context of the user, including the time of day, neighboring activities, available time for the activity, location, and weather.

At the end of each day, a feedback page appears. Users are first asked if they performed the hobby suggested the previous day. If "\textit{Yes, I had}" is selected, a follow-up question asks how satisfied they were after completing the hobby, with a rating scale from 1 (Not Satisfied) to 5 (Very Satisfied). If "\textit{No, I hadn’t}" is chosen, a second question prompts the user to specify the reason for not performing the hobby, with options such as "\textit{I was tired}," "\textit{An emergency arose}," "\textit{Wasn’t so interested}," or an open field for custom input.
In addition, insights are provided on the completion of hobbies, offering a daily and weekly summary that includes the number of suggested hobbies, those completed, and those left undone.

\section{Findings}\label{finding}
In the following section, we analyze the data from the semi-structured interviews, focus groups, and technical sessions. 
The results are organized and grouped according to the research questions. 

\subsection{Perception towards hobbies \& work-life balance (RQ1)}
This subsection reports themes and sub-themes that emerged from participants' descriptions of their perceptions toward hobbies. 

\subsubsection{Perception of Hobbies}
Participants showed varied understandings of what constitutes a hobby during the initial interviews. Few regarded leisure activities as hobbies in the traditional sense, often distinguishing hobbies from routine pastimes or recreational pursuits. However, this perspective shifted notably during the focus group discussions. Through collective dialogue, participants began to refine and expand their conceptualization of hobbies. Across all three focus groups, a shared understanding gradually emerged, leading to a more cohesive and mutually agreed-upon definition. As one participant articulated, 
\begin{quote}
    "I perform them (hobbies) in my free time just because I enjoy it, but I would not call something my hobby if I do it on a whim and regret it later or feel like my time has been wasted." (P5, FG1)
\end{quote}
It perfectly sums up their shared view and gives us two specific insights into their perspective. First, participants’ conceptualization of hobbies values personal investment, skill development, and enduring commitment, regardless of whether a physical product is created. Second, participants consistently associated hobbies with experiences that foster a sense of accomplishment and intrinsic satisfaction. It was not the outcome, but the process and emotional reward of engagement, that defined an activity as a hobby. This emphasis on affective fulfillment over material output highlights a more subjective and personally meaningful approach to leisure.

\textbf{Nuances in definition.} When asked whether hobbies are a productive part of life, most participants agreed, emphasizing that hobbies involve the creation of tangible or intangible outcomes. They extended the definition to include learning, exploration, and sports, viewing these as forms of self-improvement. A key point of debate emerged around passive activities such as watching TV, YouTube, or scrolling through social media. Initially, participants were divided, but after discussion, most concluded that such activities, when done solely for content consumption, do not qualify as hobbies. However, this changed when these behaviors supported an active hobby pursuit. As one participant noted:
\begin{quote}
    "I sometimes go to Pinterest and Instagram to get inspired by other artists, and I would consider it as an extension to my hobby (Painting)" (P3, FG3)
\end{quote}
This illustrates that young adults evaluate activities contextually, prioritizing purpose, personal growth, and contribution to a meaningful outcome in their conceptualization of a hobby. 

\subsubsection{Perceived Benefits and Drawbacks}

\textbf{Mental Health.} Hobbies were widely described as a source of joy, relaxation, and mental relief. Many participants described hobbies as a deliberate strategy to refresh their minds and reduce stress. Hobbies were positioned as a coping strategy against the intensity of academic life and other pressures. For example, one participant explained:
\textit{'When work becomes monotonous and too much to bear, I go out and take photos to refresh my mind.'} (P4, FG2).
Hobbies can function as a restorative break rather than a distraction, suggesting that hobbies were valued for their role in maintaining psychological health and energy levels.

\textbf{Self Identity.}
Hobbies were commonly described as extensions of participants' identities, deeply connected to their self-expression, family histories, life events, and everyday routines. Rather than being viewed as peripheral leisure activities, many participants emphasized the ways in which hobbies shaped who they were and reflected important aspects of their personal lives.
\begin{quote}
    "I feel like hobbies define who I am. I used to perform in team sports, and I was very collaborative and outgoing. But, now I feel I have lost that part of me to some degree." (P23, Interview)
\end{quote}
Several participants framed creative practices such as crocheting or sketching as central to how they saw themselves. These activities were not just pastimes but part of the way participants expressed individuality and creativity, serving as a medium for articulating personal interests and creative identity.

\textbf{Productivity.}
Participants described experiencing both intrinsic and extrinsic forms of productivity through hobby engagement. For hobbies involving the creation of tangible or intangible outcomes, participants reported a strong sense of accomplishment and purpose.
Participants also emphasized the restorative role of hobbies during periods of high academic or professional demand. When faced with excessive workloads and mental fatigue, leisure activities such as traveling, reading fiction, or engaging in passive creative pursuits offered cognitive respite. This could help clear the mind, reduce stress, and improve focus, enabling them to return to work or study with renewed energy and clarity. 

\textbf{Monetization and Social Validation.}
Some participants reported turning their hobbies into side hustles, which helped sustain engagement. They found that creating something with market value reinforced their motivation and made the activity appear more meaningful. Earning income from a hobby also increased its legitimacy in the eyes of family members, particularly for young adults facing pressure to prioritize work or studies. One mentioned \textit{"I regularly do it (baking). I bake cakes and sell them online; this helps me stick to it."} (P6, FG1). Here, financial return served as social validation, reducing conflict and encouraging continued participation. As one participant noted, monetization shifted their hobby from being seen as \textit{“wasting time”} to an \textit{“expression of skill.”} This external recognition, combined with personal enjoyment, strengthened long-term commitment. Thus, while not all pursued monetization, those who did found that it supported both persistence and familial approval.

\textbf{Conflict in Value.} 
Most participants described a shift in attitudes toward hobbies during the transition from adolescence to early adulthood. Personal, familial, and societal pressures increasingly framed leisure as self-indulgent or unproductive, regardless of a hobby’s intrinsic or creative value. This changing perception, often tied to expectations around academic and career success, led many to de-prioritize or abandon their hobbies. As one participant stated, \textit{“In 2018, I made a New Year’s resolution to quit gaming, because I felt like I was investing too much time in it, impacting my academics.”} (P2, FG2). Over time, this mindset not only reduced engagement but also altered emotional responses: enjoyment gave way to guilt or regret. Activities once seen as meaningful or fulfilling were reclassified as unproductive, undermining their psychological benefits. The internalization of productivity norms thus transformed hobbies from sources of curiosity and joy into symbols of wasted time, discouraging sustained participation. 

Across participants’ reflections, hobbies emerged as valued yet vulnerable practices, deeply intertwined with time, well-being, identity, and environmental conditions. Time scarcity, stemming from academic demands, life transitions, and competing priorities, is the most consistent barrier, though participants consistently expressed a wish to sustain hobbies if circumstances allowed. Despite these constraints, hobbies were described as essential for relaxation, emotional balance, and personal renewal, though feelings of guilt or perceptions of wasted time sometimes overshadowed such engagement. Beyond leisure, hobbies carried significant identity-related meanings, rooted in creativity, family expectations, cultural ties, and personal histories, reflecting their enduring role in shaping self-expression and a sense of belonging. Finally, engagement was not determined solely by individual motivation, but was also mediated by broader structural and material contexts. Environmental limitations, financial barriers, and institutional constraints restricted participation, while digital tools provided adaptive alternatives. Together, these findings illustrate that hobbies are simultaneously restorative, identity-defining, and socially embedded, yet remain fragile under the weight of time pressures and structural inequalities.

\subsection{Initiatives taken to improve Hobby Engagement (RQ2)}
Participants discussed a variety of approaches and adaptations to sustain or enhance their engagement with hobbies. Among them, four major themes were identified: personal strategies and habit change, social and contextual supports, technology and resource solutions, and environmental and resource adjustments. Participants mentioned time, change in priority, and lack of a supportive environment, such as tools, places, disconnect with friends, and familial support, as key factors influencing their disengagement. 

\subsubsection{Barriers}
\textbf{Time.} Most participants described a lack of time and shifting priorities as primary factors shaping their hobby engagement. Across the focus groups, a recurring theme was that hobbies were considered desirable and meaningful but consistently subordinated to academic, professional, or logistical demands. This finding highlights the tension between personal interests and external pressures, which often dictate how participants allocate their limited free time. Prior research aligns with these findings, demonstrating that time constraints and shifting priorities, especially related to studies and professional demands, often lead to hobbies being valued yet consistently subordinate to external responsibilities \cite{Hockey2024, FasterCapital2025, IEUniversity2025}. Several participants reported that their hobby frequency diminished as life circumstances evolved. A graduating student noted:
\begin{quote}
“This year, I haven’t painted at all. But before, I finished at least one painting every two to three months.” (P4, FG3)
\end{quote}
This pattern suggests that hobbies are vulnerable to being squeezed out by competing obligations, with participants reflecting nostalgically on periods of higher engagement.

\textbf{Priority.} Participants consistently reported that hobbies are often deprioritized in favor of immediate work and responsibilities. As one participant observed, “When I was younger, I used to perform my hobbies less during exams; now I feel like every day has become like this.” (P14, Interview). The constant demand of academic, professional, and personal obligations has led to a sense of perpetual urgency, leaving little room for leisure. Many described feeling \textit{“physically and mentally drained”} by the end of the day, making it difficult to engage in activities that require effort or focus, even for those they enjoy.

\textbf{Environment.} Participants also mentioned a changing environment as a key factor influencing the reduction of hobby involvement or total disconnect from hobbies. They highlighted the change of place, lack of community, growing distance from childhood friends, and breakdown of supportive tools exacerbate hobby participation. These can often create a point of friction that turns enjoyment into frustration. One noted, \textit{"In High School I used to play cricket with my childhood friends on the playground near our house. Now that I have moved to the university dormitory, I have neither of those."} (P7, Interview).

\subsubsection{Personal Strategies and Habit Change}
Participants actively described a range of individual-level strategies to regulate and improve their engagement with hobbies. These strategies reflected conscious decision-making, habit formation, and adaptive behavior, often shaped by academic pressures and time constraints.

\textbf{Supportive Hobbies.} Some participants reported adopting new hobbies that aligned with their academic and career goals, such as programming, software development, hardware projects, product design, and writing. These activities were valued not only for their enjoyment but also for their relevance to professional development. Participants described them as sustainable because they reinforced skills needed in their studies and future careers, making the time investment feel justified. This alignment reduced conflict with personal or familial expectations around productivity. By bridging personal interest and instrumental benefit, these hobbies were more likely to be maintained over time, illustrating how integration with long-term goals can support continued engagement in student life.

\textbf{Goal-setting.} Some recalled setting explicit goals to sustain hobby engagement. These structured approaches, however, were not always sustainable in the face of competing demands: 
\begin{quote}
``I used to set goals for reading a certain number of pages daily, but now I can’t manage it due to all the things I need to juggle.'' (P1, FG3) 
\end{quote}
This illustrates how initial enthusiasm for structured engagement could be eroded by limited time and shifting priorities.

\textbf{Small Daily Targets or Micro-Habits.} While large-scale goals were difficult to sustain, several participants turned to smaller, more achievable targets as a way to keep hobbies alive amidst busy schedules. For instance: 
\textit{"I try to read at least one chapter a day."} (P6, FG3) 
These micro-habits demonstrate attempts to integrate hobbies into daily routines in ways that felt more realistic and attainable.

\textbf{Value Substitution.} In some cases, participants sought to manage their hobbies by replacing one activity with another that better aligned with their academic or personal goals.
Hobby engagement is not only about continuation but also about strategic substitution, where hobbies considered less beneficial were replaced with more productive or socially acceptable alternatives.
This benefit may come in the form of a strategic skill gain or financial support to the participants. We also observed that individuals who engage in hobbies that create or manage tangible or intangible products are more likely to retain those hobbies. These attributes to the items act as a reminder in daily life for the participants to get back to the hobby and give a sense of accomplishment.

This suggests that for certain creative or skill-based hobbies, preparation and background effort were necessary steps to overcome barriers and sustain engagement.

\subsubsection{Social and Contextual Supports}
In addition to individual strategies, participants highlighted the role of social and contextual factors in sustaining their engagement with hobbies. Social environments, family influence, and purposeful use of leisure time emerged as key supports that shaped how hobbies were practiced and valued.

\textbf{Using social context/peers to sustain engagement.} Peer presence often acted as a catalyst for hobby participation. Some hobbies, particularly those that were interactive or group-based, were heavily influenced by whether friends were available to join. As one participant explained: 
\textit{``When my friends are around I play; if not, I skip playing.''} (P3, FG2) 
This illustrates how social context not only motivated engagement but also created accountability, with peers serving as informal enablers of hobby practice.

\textbf{Family Teaching and Support.} Family members also played a vital role in initiating and sustaining hobbies, particularly those tied to cultural or domestic practices. For instance, one participant shared: 
\begin{quote}
``Around five years ago, I learned to bake from my mother. I enjoy baking lasagna and bakery items, but mostly I love baking cakes.'' (P2, FG3)
\end{quote} 
Such intergenerational transfer of skills underscores how hobbies can become embedded within family traditions, where knowledge, resources, and encouragement are passed down and integrated into personal identity.

\textbf{Planned Mental Breaks.} Participants further described using hobbies as intentional forms of rest and recovery within demanding schedules. Unlike spontaneous leisure, these breaks were often purposeful and tied to mental health and well-being. One participant reflected: 
\textit{``I go out and take photos to refresh my mind.''} (P4, FG2).
This suggests that hobbies were not only recreational activities but also strategic tools for stress relief and self-care, deliberately incorporated into routines to counterbalance academic or personal pressures.

\subsubsection{Technology and Resource Solutions}\label{kf4}

Technology played a dual role in participants’ experiences of hobby engagement; it provided valuable tools for learning, creativity, and sustaining motivation, while also introducing new distractions that competed with leisure pursuits. Participants highlighted how digital resources enabled them to maintain continuity in their hobbies, but they also acknowledged the challenges of managing excessive reliance on technology.

\textbf{Online Tutorials to Maintain Skills.} Several participants described how online resources, particularly video tutorials, supported ongoing skill development. As one explained: 
\textit{``Sometimes, I check out painting watchalongs on YouTube. It helps me pick up minor tricks.''} (P3, FG3). 
Such practices reveal how digital media can extend the accessibility of hobbies by providing continuous guidance and inspiration, even when formal instruction is unavailable.

\textbf{Deferred Learning Resources.} In some cases, participants used technology to archive content for later use, reflecting a pragmatic adaptation to time limitations. For example: 
\textit{``I watch crocheting videos and save them so I can try them during semester breaks.''} (P1, FG3).
This illustrates how technology facilitated long-term engagement by allowing participants to defer practice until academic or personal pressures subsided. Others described how digital platforms acted as gateways to hobby engagement by linking inspiration, materials, and practice into a cycle. Hobbies were often scaffolded by digital media, where watching tutorials led directly to experimentation and practice, although this process was sometimes disrupted by time scarcity. Participants also credited digital content with inspiring new creative directions. Here, technology served as a catalyst for exploration and skill diversification, encouraging participants to expand the scope of their hobbies.

\subsubsection{Environmental and Resource Adjustments}
Participants also emphasized the importance of material and environmental conditions in shaping their ability to engage with hobbies. Unlike personal strategies or social supports, this theme highlighted the external resources and contextual adjustments that were often necessary before a hobby could be meaningfully pursued.

\textbf{Obtaining Equipment.} 
Access to appropriate tools and resources can encourage hobby engagement. Without the required equipment, participants were unable to begin or sustain certain practices. As one participant explained: 
\begin{quote}
``I wanted to do photography for a long time, but didn’t have the equipment… Once I managed to get it, I started photography.'' (P4, FG2) 
\end{quote}
This underscores the central role of material accessibility in enabling hobbies, where the acquisition of resources acted as a turning point for engagement.

\textbf{Shifting to Feasible Hobbies.} 
In addition to acquiring resources, participants also adapted their hobbies to better align with personal circumstances such as time availability and competing commitments. One participant reflected: 
\textit{``I used to sketch, but I changed and shifted to digital art [due to time/obsession].''} (P5, FG2). 
This suggests that hobbies were not always abandoned outright but rather reshaped to remain compatible with changing contexts. By shifting to more manageable forms of creative expression, participants demonstrated flexibility in maintaining leisure activities even when constraints limited their original preferences.

Participants demonstrated a range of adaptive strategies to sustain hobby engagement while negotiating personal interests against external pressures. These included both preventative adjustments, such as quitting or substituting activities, and sustaining tactics like micro-habits and deliberate planning, underscoring their agency in shaping hobby practices despite constraints. Engagement was rarely an isolated pursuit; rather, it was reinforced through social and contextual supports, with friends, family, financial incentives, and collective routines providing motivation, guidance, and emotional sustenance. Technology played a dual role, facilitating access to resources, communities, and knowledge while simultaneously introducing distractions that competed for attention. Finally, environmental and material conditions proved decisive, as access to equipment and supportive spaces often determined whether hobbies could be maintained, requiring participants to adapt through feasible substitutions or compromises. Taken together, these findings show that hobby engagement was an active process of negotiation, shaped by individual agency, social networks, technological tools, and material environments.

\subsection{Promoting Hobby Through External Support (RQ3)}
When participants were asked to compare the time it takes to engage in their hobbies to the windows of free time they get for leisure, most noted that they do get one or more time windows that can fit their hobbies. When asked whether they use that time for hobbies or not, participants noted that they rarely use it for hobbies. One participant noted.
\begin{quote}
    "Now that I think about it, I do get time for it (painting), but I rarely do. It just does not cross my mind." (P4, FG3)
\end{quote}
When asked to explain further, they added that this forgetfulness may result from a hectic daily schedule, tiredness, and an affinity for social media consumption due to ease of access. 

\subsubsection{Reminders and Notifications}\label{reminders}
When asked whether reminders could support hobby engagement during leisure time, a majority of participants agreed they would be helpful, at least in prompting awareness or intention to participate. Some acknowledged limitations, noting that actual engagement depends on contextual factors such as environment, access to tools, and mental state. Nonetheless, they recognized that even a simple prompt could increase the likelihood of participation. 

When queried about using alarms, reminders, or to-do apps for hobby tracking, most reported not using such tools. As one participant explained:
\begin{quote}
    ``I never tried. I have a hard time keeping up with the work schedule. I do not have the time and energy to micromanage leisure.'' (P1, FG2)
\end{quote}
This reflects a tension between the desire for support and the reluctance to impose structure on leisure, suggesting that reminders should be subtle, context-sensitive, and low-effort to avoid feeling burdensome. 

\subsubsection{Adaptability}
Participants emphasized that their dynamic routines require more than static tools like phone alarms or basic reminder systems. Those who had used to-do lists or PI systems to manage hobbies reported discontinuing use after a short period, citing inflexibility as a key limitation. As one participant noted:
\begin{quote}
    "Sometimes the system would give me a notification that I could not perform at that moment, so I would put it to snooze. But after a while, I realized I just kept on ignoring it after the first time, 'cause I knew what it was about." (P24, Interview)
\end{quote}
This illustrates how rigid notifications become ineffective when they fail to account for real-time context, eventually leading to habituation and disengagement. 

Participants suggested that a more adaptive system, one that recommends hobbies based on current environment, availability, and personal relevance, would significantly improve engagement. For individuals with multiple hobbies, the ability to dynamically suggest a suitable activity in the moment was seen as crucial. Furthermore, the comment highlights a behavioral pattern: once a hobby-related task is deferred, it often remains neglected, accumulating in a backlog with little chance of revival. This underscores the need for intelligent, context-aware systems that resurface or reframe pending activities in relevant future contexts, rather than repeating or archiving them. 

\subsubsection{Overcoming Barriers}
Participants highlighted the variability of their daily contexts, such as location, time availability, and social environment, and expressed a need for a system that adapts hobby suggestions accordingly. When asked to elaborate, they suggested alternatives such as engaging in different hobbies suited to the situation, performing hobby-supporting activities (e.g., watching tutorials or following updates), or exploring new interests they might enjoy. This indicates a preference for flexible, context-aware support that accommodates shifting circumstances while maintaining engagement in meaningful leisure activities.

\subsubsection{Timing and System Engagement}\label{Timing}
Participants emphasized the importance of minimal intrusiveness in system interactions. When asked about the frequency and timing of notifications, most expressed a strong preference against frequent alerts, particularly during work or study hours. Instead, they suggested context-sensitive prompts that align with natural breaks in their routines. One participant highlighted a preferred trigger:
\begin{quote}
    "As I spend most of my free time on my mobile phone, it will be convenient if the system reminds me whenever I pick up my phone during leisure. This can remind me like: Oh! I’ve got something better to do." (P24, Interview)
\end{quote}
This idea resonated strongly in focus group discussions. Participants supported the concept of timely, non-intrusive nudges, specifically suggesting that reminders be delivered within identified “leisure windows” rather than at random intervals. They proposed using large, visible widgets on their lock or home screen as a passive but effective alternative to push notifications. Since these are the first elements they see when unlocking their device, such visual cues could gently redirect attention toward meaningful activities, increasing the likelihood of engagement. 

Regarding reflection and planning, most participants preferred receiving a daily summary and next-day schedule shortly before bedtime. Given that the system would know their routines, they suggested an automated prompt 30 to 60 minutes before sleep to review the day’s hobby engagement and preview upcoming opportunities. This reflective window would allow them to assess what supported or hindered their participation and make intentional adjustments, simultaneously showing the next day's routine to plan beforehand. As one participant explained:
\begin{quote}
    "If the system tells me that I can play football tomorrow, I can prepare to take my bat and ball and ask my friends to come prepared to the campus too. But if I get it just in time, I may not have the chance to prepare." (P3, FG2)
\end{quote}   
Participants also emphasized the importance of tone, wanting the system to be supportive and encouraging rather than punitive. They expressed concern that negative feedback for missed activities could lead to disengagement. One participant cited Duo, the gamified mascot from Duolingo, as a positive example, praising its use of humor, empathy, and positive reinforcement to sustain motivation without compromising mental well-being. This highlights a desire for systems that promote long-term engagement through compassion and encouragement, aligning with principles of sustainable behavior change and emotional support. 

\subsubsection{Push toward Engagement and Fulfillment}
While prior studies and case analyses indicate a general preference for high user customization in digital systems \cite{pieritz2021personalised, bol2019customization, marathe2011drives}, most participants in this study expressed a contrasting desire toward a more autonomous system requiring minimal manual input. They emphasized the importance of seamless integration with existing digital routines, particularly through synchronization with calendar and productivity apps such as Google Calendar and Notion. Rather than manually entering hobby-related tasks or preferences, participants wanted the system to automatically infer availability and context from these integrated sources. 
When it came to customization, participants favored lightweight, intuitive interactions over complex configuration. They requested simple, gesture-based controls, such as drag-and-drop for rescheduling activities and swipe-based navigation for quick adjustments for easy, on-the-go modifications without disrupting their workflow. This reflects a preference for effortless personalization systems that adapt to users with minimal friction, balancing automation with just-in-time control. 

\subsubsection{Privacy and security} \label{security}
Given that a context-aware system would analyze a significant portion of participants’ daily routines and personal behaviors, privacy was a prominent concern. Several participants referenced data breaches (e.g., awareness of major incidents remains low even among affected individuals \cite{bhagavatula2021breach}) and expressed unease about sharing granular lifestyle data (e.g., location-based inferences surprising users \cite{boutet2025m}; smart-home inference risks \cite{ZhengApthorpeChettyFeamster2018}). and expressed unease about sharing granular lifestyle data with cloud-based services. At the same time, they acknowledged that much of this information, such as schedules and to-do lists, is already stored in apps like Google Calendar, Notion, and task management tools, often synced to the cloud. 

To mitigate risks, participants proposed a minimal-data approach: personal data should remain stored locally on the device and only be sent to the cloud when necessary for processing hobby suggestions. After processing, they emphasized that data should be promptly deleted, with no long-term retention. They also recommended removing directly identifiable information, such as IP addresses and MAC addresses, and personal names, as these details are irrelevant to generating hobby recommendations and only increase privacy risks. 

Participants, including those with computer science backgrounds, recognized the potential of using LLMs as context-aware agents to avoid training on personal data. But highlighted critical concerns regarding API-based services like OpenAI’s ChatGPT, which log and retain data for training \cite{openai_privacy_policy, openai_court_order, openai_retention_api}. They noted that while deploying full LLMs locally on mobile devices is currently infeasible due to hardware limitations, relying on third-party APIs introduces privacy vulnerabilities, particularly because these services often log user inputs and may use them for model training. As such, they emphasized the need for extreme caution when integrating external APIs, including strict limitations on data sharing and ensuring the assurance of anonymization. 

They further called for clear, accessible disclosures about how data is used, stored, and deleted, along with a robust opt-out mechanism that allows users to leave the system at any time with all associated data permanently erased. These expectations underscore a demand for privacy-conscious design, where transparency, user control, and proactive risk mitigation are central to building trust.

Participants acknowledged having sufficient leisure time windows to pursue hobbies but reported frequent neglect due to forgetfulness, fatigue, and habitual social media use. While reminders were seen as potentially beneficial for increasing awareness and intention, participants resisted rigid or intrusive tools, citing cognitive load and inflexibility. Static systems like alarms or to-do lists were often abandoned due to poor alignment with dynamic routines, leading to habituation and disengagement. Instead, participants favored adaptive, low-effort systems that recommend hobbies based on real-time context, such as location, schedule, and mental state, and resurface deferred activities meaningfully. Ideal interventions included passive cues (e.g., home screen widgets) triggered during natural leisure moments, particularly upon unlocking mobile devices. Evening reflections for reviewing engagement and planning next-day opportunities were also valued. Participants preferred autonomous systems integrated with existing calendars, requiring minimal manual input, supported by simple gesture-based controls. Privacy concerns were prominent, with demands for local data storage, minimal cloud processing, data anonymization, and transparent policies. There was strong caution against third-party APIs that retain user data. Overall, findings advocate for intelligent, context-sensitive, and privacy-preserving systems that gently nudge users toward meaningful leisure through personalization, timing, and empathetic design, aligning with principles of sustainable behavior change.

\begin{figure}[ht]
    \centering
    \includegraphics[width=1\linewidth]{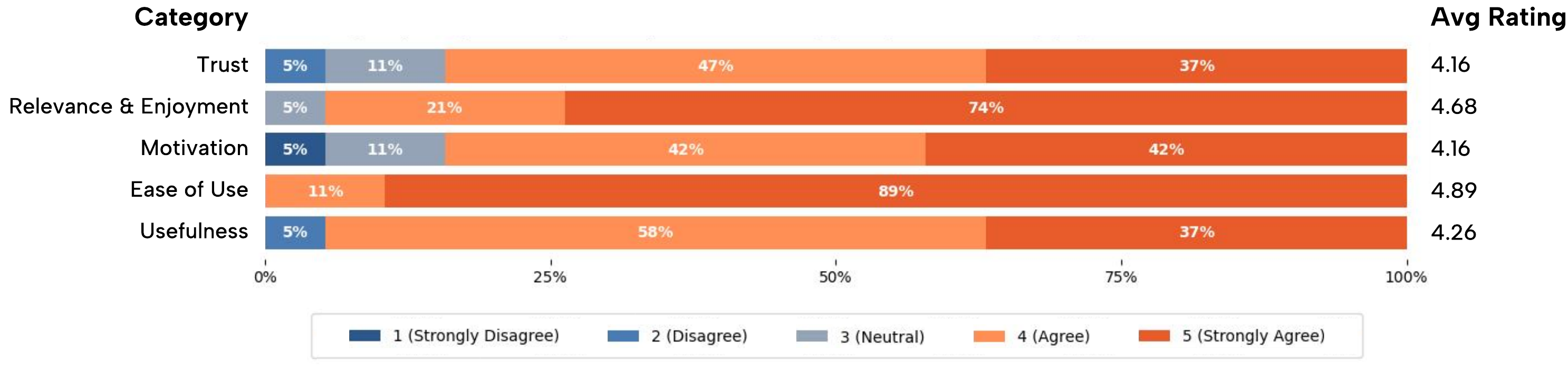}
    \caption{Participant Responses (N = 19) to Hobby Engagement System: Percentage of participants rating each aspect from 1 (strongly disagree) to 5 (strongly agree)}
    \Description{In this Likert scale graph, participant responses to the proposed idea were highly positive. Ease of Use received the highest average rating of 4.89, with 89\% of participants giving it the top score of 5 (Strongly Agree). Relevance \& Enjoyment was also rated very highly, with an average of 4.68. Categories like Usefulness (4.26), Trust (4.16), and Motivation (4.16) also scored well, with the majority of users agreeing or strongly agreeing with the statements. The data shows minimal disagreement across all categories, indicating a strong positive reception for the system.}
    \label{likert_scale}
\end{figure}

Fig.~\ref{likert_scale} shows the ratings given by the focus group participants based on the system presentation. The results indicate that participants rated the system highly across all evaluation dimensions, with particularly strong agreement on \textbf{Ease of Use} ($\sigma = 0.32$) and \textbf{Relevance \& Enjoyment} ($\sigma = 0.58$). \textbf{Motivation} ($\sigma = 1.01$) and \textbf{Trust} ($\sigma = 0.83$) also scored positively, though with slightly higher variability among responses. Overall, the ratings suggest that the system was perceived as both supportive and user-friendly in fostering hobby engagement. The comprehensive Likert-scale questions are provided in Section~\ref{likert} (Appendix A).

\begin{table}[ht]
    \centering
    \caption{Overview of the most relevant alignments, extensions, and disconnects related to previous work}
    \begin{tabular}{p{0.5cm}p{6.5cm}p{7.5cm}}    
        \toprule
        \textbf{RQs} & \textbf{Alignment with previous work} & \textbf{Disconnects and extensions related to previous work}\\
        \midrule
        \textbf{RQ1} &  
        - Hobbies are productive, joyful, relaxing, and provide mental relief \cite{pressman2009enjoyable}.
        
        - Perceived pros(health, identity, productivity, financial, social) \cite{pressman2009enjoyable, li2021influence, lagunescordoba2022better} and cons(time loss, shifting priorities, responsibilities) \cite{tonietto2021wasteful} . 
        
        - Engagement of hobbies are driven by to self-expression, family histories,skill development, life events, and relaxation \cite{bottero2015practising, moore2021motivates, bohanek2025construction}.
        
        - Environmental constraints (tools, space, community) resist participation \cite{selvaratnam2021constraints, yang2012home}.
        
        & - Uncovered tensions between personal hobby interests and increasing responsibilities in young adults. 
        
        - Extended “resource \& motivation limitations” as distinct but as influential as academic/work obligations. \cite{elmahgoub2025barriers, martinez2020barriers}.
        
        - Documented a mixed/nuanced understanding of hobbies based on purpose.
        
        - Emphasized longitudinal losses (connection to hobby communities over time) that prior work has underspecified 
        \cite{kawai2020factors, guo2025hobby, uemura2025participation}.

        - Identified that earning income from a hobby enhances its perceived legitimacy, helping individuals stay connected with their hobbies.

 \\
        \midrule
        
        \textbf{RQ2} &  
        
        - People use achievable goals, structure time intentionally, and acknowledge incremental progress to remain engaged \cite{Tipsj2025, RealityPathing2024}.
        
        - Re-engagement strategies: effortful restart of old hobbies, alignment with work/study, exploring new hobbies, indirect engagement\cite{Ryan2000}.

        - Sustained connection with peers helps sustain hobbies \cite{Khan2023, JAGES2023, Inspire2024}.

        & - Extended individual habit literature by foregrounding environmental \& contextual interactions. 
        
        - Presented a multi-layered concept (individual, social, technological, environmental dimensions) influencing the viability of hobby strategies \cite{Inspire2024, StudyDigitalHealthCommunity2023, Badicu2016}.
        
        - Shown resource availability \& real-world context adaptations to decide whether strategies scale, which lacks in literature, eg, \cite{Stebbins2007, Iwasaki2007}
        
        - Discussed diverse retention patterns (complete loss vs. diversification into new sets).\\
        
        \midrule
        \textbf{RQ3} 
        &- Participants prefer fewer intrusive alerts, especially during work/study \cite{Ohly2023}. 
        
        - Value seen in context-aware systems: input (import/create/update), output (dashboard/calendar/progress), planning support, and supporting tasks \cite{Schnabel2016, Adomavicius2015}. 
        
        - Systems can help overcome barriers by informing ahead and offering aligned tasks \cite{rooksby2014personal}.
        
        - Privacy/security concerns surface around personalized suggestions \cite{patel2015wearable, bhagavatula2021breach, boutet2025m, ZhengApthorpeChettyFeamster2018}.
 
         & 
         - Traditional tools (alarms/calendars/todo apps) help, but are limited for dynamic routines.
         - Argued for deeper personalization: combine PI \cite{li2010stage}, past engagement history\cite{froehlich2007ubifit}, and context awareness (not just reminders)\cite{dey2001understanding}, which lack combining in prior research and existing applications, eg, \cite{habitlab2017, qloo2020, happifields2023, habitharmony2021, twilio2022hobbybot}.
         
        - Suggested environment-sensitive hobby recommendations (preferred hobby depends on the surrounding context). 
        
        - Proposed new features beyond classic reminders: task-suggestion when nothing aligns, prep notifications, automated supporting subtasks, and rescheduling heuristics.
        
        - Raised privacy and security tradeoffs (concerns) when using generative models for personalization in hobby engagement \cite{westcott2024privacy, padariya2025privacy, schulz2024impact}.\\

        \bottomrule
        
    \end{tabular}
    
    \label{align-RQs}
\end{table}

\section{Discussion}

Our findings extend and nuance existing literature on hobbies and leisure engagement by exploring new dynamics within personal, contextual, and technological dimensions. Table.\ref{align-RQs} summarizes our results that both align with and diverge from existing literature.

Consistent with prior research, we found that hobbies serve as sources of joy, relaxation, and mental relief, while also being shaped by perceived benefits and trade-offs such as productivity, financial costs, and shifting priorities. Similar to earlier studies, hobbies were tied to self-expression, life events, and routines. However, our results go further by exposing the tensions young adults face as their personal interests compete with increasing academic and work responsibilities. We show that “resource and motivation limitations” should be considered alongside academic obligations as critical barriers to leisure engagement. Moreover, while prior work has emphasized environmental constraints such as time and space, our participants highlighted how legitimacy, such as earning income from a hobby, can reinforce sustained participation. These findings suggest a more situated and nuanced understanding of hobbies, highlighting how legitimacy and long-term community connections influence engagement trajectories.

We found strong alignment with previous literature, suggesting that people maintain hobbies through the use of achievable goals, intentional time structuring, and incremental progress. Strategies for re-engagement, such as effortfully restarting old hobbies or leveraging peer support, were consistent with past findings. Our contribution lies in extending individual habit literature by foregrounding environmental and contextual influences, which determine the viability of these strategies in practice. This multi-layered model (spanning individual, social, technological, and environmental dimensions) offers a richer lens for examining hobby practices than existing individual-centric approaches. Importantly, we identified real-world adaptations people employ to overcome resource constraints and documented distinct retention patterns; some participants experienced complete disengagement, while others diversified into new hobbies. These insights highlight the dynamic and context-sensitive nature of hobby re-engagement, providing actionable directions for system design.

Our study reinforces prior work showing that participants value lightweight, context-aware systems, especially when they avoid intrusive interruptions during work or study. Features such as importing or updating progress, supporting resuggestions, and offering planning support resonated with our participants. Building on prior findings regarding reminders and habit tools, we argue for deeper personalization by combining PI with context-awareness. Unlike static alarms or calendars, hobby-support systems must accommodate dynamic routines and contextual factors, such as available resources or social settings. Our participants also expressed concerns about privacy and security, particularly in relation to personalized suggestions generated by AI-driven tools. These concerns highlight the importance of striking a balance between personalization and transparency, as well as user control. By proposing design features such as environment-sensitive recommendations, context-driven rescheduling heuristics, and subtasks aligned with hobby goals, we extend the scope of prior work on PI to address the specific needs of hobby engagement.

\textbf{Summary and Implications}.
Taken together, our findings underscore the importance of viewing hobby engagement not simply as an individual leisure pursuit, but as a complex interplay of personal motivations, contextual resources, and technological scaffolding. We contribute:
\begin{enumerate}
    \item A more nuanced understanding of leisure practices and preferences of young adults, particularly the interplay between priorities, loss or disconnects, and long-term change of hobby practices.
    \item A multi-layered model of hobby strategies that accounts for environmental and contextual factors, extending habit literature.
    \item Design implications for context-aware systems that balance personalization, privacy, and adaptability to real-world constraints.
\end{enumerate}

These contributions highlight how HCI can support sustained hobby practices and, by extension, promote creativity, identity development, and well-being. 
Based on these insights, we derive a set of evidence-based design guidelines aimed at supporting meaningful, sustainable hobby engagement. These guidelines not only inform the development of future hobby-support systems but also contribute to ongoing research on technology-enabled well-being, PI, and the role of digital tools in fostering enriching leisure practices. 

\subsection{Design Considerations and Guidelines for a Hobby Engagement System}
In this study, we examined users’ perceptions, the initiatives they take, and their reception of systems designed to support hobby engagement. We also explored how our proposed system, integrating PI and a Context-aware AI agent, can enhance their preferred hobby participation. Findings from the previous section (Section. \ref{finding}) underscored the importance of designing such systems around familiar and personally meaningful hobbies. Specifically, RQ3 highlighted additional considerations for building an effective hobby engagement system. Based on these insights, we propose a set of recommendations for a user-centric system that supports, personalizes, and enhances hobby engagements.

\subsubsection{Support System Platform} To ensure ease of access and broad adoption, the participants overwhelmingly preferred a mobile application as the main platform for hobby support. This aligns with the existing habits of users in managing daily tasks, schedules, and communications on personal devices \cite{poulova2019use}, allowing seamless integration into daily routines. The portability and constant availability of smartphones allow for just-in-time interventions, particularly useful for context-aware suggestions (e.g., recommending a hobby based on free time or location). Participants emphasized that a native app would maximize accessibility and usability. While some suggested optional integration with wearables (e.g., for stress or activity tracking), the core functionality should remain fully accessible through the mobile interface. No participants favored standalone desktop or web-only versions, citing lower immediacy and engagement. Therefore, designing for mobile-first interaction is critical to ensuring consistent and convenient hobby support.

\subsubsection{Adaptive Systems through Context Awareness and PI}
\begin{figure*}[ht]
    \centering
    \includegraphics[width=1\linewidth]{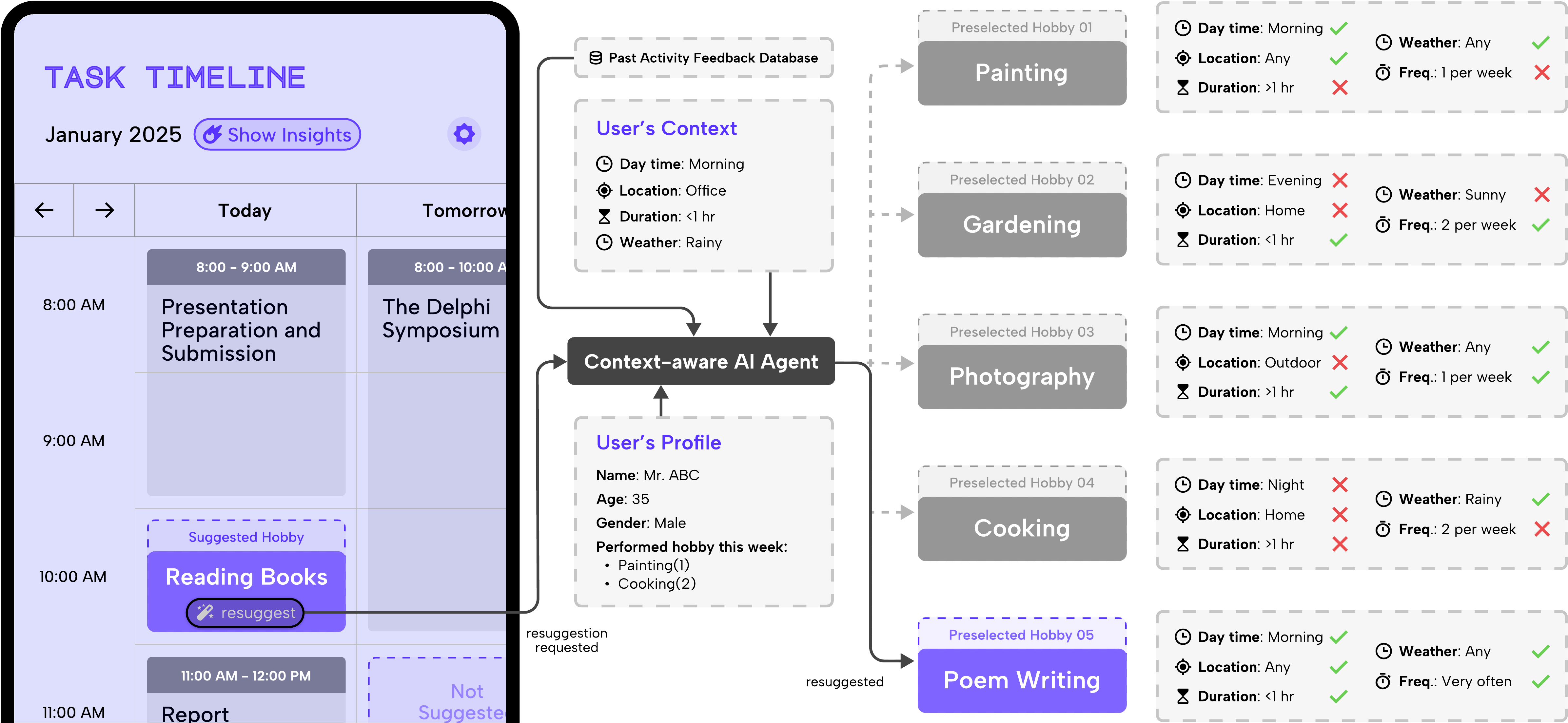}
    \Description{In this Figure, information such as the user's location, time, and weather, along with their personal preferences and past activities, is input into the content-aware AI agent. The agent then utilizes this data to provide a personalized hobby suggestion, ensuring that the recommendation aligns with the user's current context and individual interests.}
    \caption{The context-aware agent integrates dynamic environmental data with individual user profiles to generate hobby recommendations that are responsive to both real-world conditions and personal preferences.}
    \label{context_aware}
\end{figure*}

The system should leverage both extrinsic and intrinsic contextual data to deliver adaptive and personalized suggestions. Extrinsic inputs, such as location (e.g., home, work, commuting), time of day, and weather, can enable situation-aware recommendations. These cues help align suggestions with feasible opportunities for engagement. The system should prioritize listed hobbies that fit in a given context. If they do not, the system suggests a new hobby based on the user's preferences, and if that fails, it suggests hobby-related content or a micro-action to the user. In parallel, intrinsic variables derived from PI, including past interactions with suggestions, frequency of engagement, self-reported ratings, and user-inputted reasons for non-engagement, are critical for modeling individual behavior patterns. Over time, this data reveals recurring obstacles (e.g., fatigue after work) and “happy paths” (e.g., high engagement on weekend mornings), enabling more informed suggestions and reflective feedback as shown in Fig.\ref{context_aware}. By visualizing these patterns, the system helps users identify when and why they disengage, fostering self-awareness and enabling intentional adjustments. This dual-layer adaptation ensures recommendations evolve with the user’s lifestyle, increasing relevance and reducing decision fatigue. However, transparency in data use and user control over sensitivity settings are essential to maintain trust, as evidenced in KF.\ref{security}.

To enable consistent and contextually aligned recommendations, we suggested a role-based prompting approach, which has been shown to be effective in guiding large language models for personalized recommendations \cite{wei2024llmreclargelanguagemodels, ouyang2022traininglanguagemodelsfollow}. A detailed breakdown of the prompt structure and the input–output JSON design is provided in Section. \ref{prompt-breakdown} (Appendix C: Prompt Breakdown), where we illustrate how contextual and behavioral variables are mapped into the prompt to generate adaptive hobby recommendations.

\subsubsection{Planning and Review}\label{SDpan}
The system should streamline routine management by enabling seamless synchronization with external productivity tools (e.g., Google Calendar, Notion, etc) to reduce manual data entry. Leveraging existing user data can also enhance the personalization and relevance of recommendations. In addition, the system should support routine planning during the pre-sleep period (approximately 30–60 minutes before bedtime), enabling users to preview tasks for the following day alongside suggested hobby activities. This preparatory step can help users plan how hobbies will fit into their free time, fostering a sense of readiness and control. Furthermore, the system should incorporate a lightweight feedback mechanism at the end of the day, allowing users to provide feedback on their hobby engagement. This feedback can be stored and subsequently used to refine and personalize hobby recommendations for the following day. By combining cross-platform interoperability, pre-sleep planning, and reflective feedback, the system can provide continuity, reduce redundancy, and promote both productivity and well-being. 
\textit{As evidenced in KF.\ref{Timing}, participants emphasized the importance of reviewing upcoming routines in conjunction with suggested hobbies before sleep, while also valuing the ability to store daily engagement data for generating more personalized recommendations.}
Prior research shows that writing a to-do list for the next day has been shown to reduce cognitive load and significantly speed sleep onset, supporting the value of pre-sleep planning for mental clarity and well-being \cite{scullin2018effects}.

\subsubsection{Reminders and Notifications}  
According to KF.\ref{Timing} participants emphasized that timely, low-intrusion reminders, delivered via device notifications or passive widgets on the lock and home screens. This can effectively prompt hobby engagement without disrupting work or study. These nudges were valued not only for increasing visibility but also for acting as intentional barriers to mindless leisure, such as aimless social media scrolling. To balance hobbies with work and study, participants preferred reminders that are subtle but noticeable, using minimal text or ambient visual cues. Crucially, timing was identified as a key factor: suggestions should be delivered just before a feasible engagement window (e.g., after finishing a class or during the start of free hours), rather than interrupting ongoing tasks. As shown in \ref{SDpan}, participants want to preview their routines early in order to plan beforehand. This allows just-in-time system notifications to be effective.

Recent systematic reviews of digital behavior-change interventions demonstrate that well-timed, technology-based prompts can significantly improve user engagement and adherence across domains, from health to educational technologies \cite{alkhaldi2016effectiveness}. Additionally, randomized controlled trials indicate that electronic reminders delivered via mobile devices effectively increase targeted behaviors, even among participants who initially report limited time or motivation \cite{antoine2016effect}.  

\subsubsection{Milestone Tracking and Incentives for Engagement}

The system should incorporate milestone tracking functionality, enabling users to monitor their progress through small, manageable increments. Additionally, the integration of motivational incentives, such as rewards, achievement badges, and progress indicators, can foster sustained user engagement and encourage continued participation in their hobbies. The inclusion of visual representations of progress (e.g., charts, graphical indicators, or digital badges) can further enhance user motivation by providing tangible evidence of accomplishment in the PI.
\textit{As evidenced in KF.\ref{Timing}, users highlighted the importance of tracking small milestones to keep them motivated and acknowledge their progress along with motivational support.}
Empirical controlled-trial research in gamification demonstrates that combining points, badges, and challenges significantly enhances users' motivation and emotional engagement \cite{agrawal2023digital}. Moreover, long-term reading habit formation was markedly improved, sustained engagement remained 75\% higher in the intervention group even 12 weeks post-contest, highlighting the efficacy of structured, habit-forming interventions \cite{Coelho2025TheIO}.

\subsubsection{Balancing Engagement and Moderating Novelty-Seeking}  
The system should support balanced hobby engagement by preventing overuse and curbing compulsive novelty-seeking. Some participants noted that enjoyable activities can become addictive, thereby hindering work or study. To mitigate this, the system should limit the frequency of new suggestions, batch options for later review, and introduce reflective pauses before delivering additional content. These controls help reduce impulsive switching and decision fatigue, promoting intentional engagement over passive consumption.  

Evidence from digital addiction research highlights risks of unregulated interactions \cite{Tabish2025}, while studies on gamification show that motivational features must be carefully calibrated to avoid overuse \cite{lukka2023development}. Algorithm-driven platforms further demonstrate how unchecked recommendations foster addictive patterns \cite{nie2025algorithmic}. Thus, the system should incorporate adaptive safeguards—such as usage alerts or cooldown periods, particularly when prolonged engagement is detected. By balancing discovery with restraint, the design can sustain motivation without encouraging harmful loops, ensuring leisure remains restorative rather than overwhelming.

\subsubsection{Privacy by Design}  
Given the sensitivity of behavioral and contextual data, such as location, routines, and engagement patterns privacy must be a foundational principle in the system’s design. Participants expressed significant concerns about data breaches, unintended inferences (e.g., from location or smart home data), and risks associated with cloud-based storage, particularly when using third-party services that retain user inputs for training \cite{bhagavatula2021breach,boutet2025m,ZhengApthorpeChettyFeamster2018}. While they acknowledged that platforms like Google Calendar already collect similar data, they emphasized that a hobby-support system should minimize exposure, not normalize surveillance.

To address these concerns, the system should adopt a minimal-data approach: processing personal data locally on-device whenever possible, avoiding unnecessary transmission to external servers. When cloud processing is required, data should be anonymized by stripping identifiers and automatically deleted post-processing, with no long-term retention. Integration with external APIs, including LLMs, must be approached cautiously; participants stressed the need for strict data-sharing limits, opt-in consent, and use of privacy-preserving alternatives (e.g., on-device models as hardware permits).  

Users must receive clear, accessible explanations of data practices, including what is collected, how it is used, and when it is deleted. A robust opt-out mechanism should allow full account deletion with irreversible data erasure. By prioritizing local processing, user control, and proactive disclosure, the system can foster trust and ensure privacy is not compromised for personalization.

\subsection{Limitation and Future Work}
While our study identified several factors shaping perceptions of hobbies and the reception of the proposed system, our interview and focus group methods did not fully explore the interdependencies between individual motivations, contextual constraints, and system-mediated engagement. Future research could investigate these dynamics more systematically, particularly how factors such as time pressure, perceived value of hobbies, and social influences interact to shape engagement. Furthermore, additional work could examine the consequences of these dynamics for long-term well-being and sustained hobby participation.

Qualitative methods such as interviews and focus groups provided us with rich insights into participants’ perceptions and reactions to our prototype; however, these approaches also limit generalizability. Our participants ranged between 21 and 26 years old, who were either undergraduate students or recent graduates. We intentionally targeted this demographic because the prior survey report \cite{ATUS_2025} suggested that hobby engagement often begins to decline during early adulthood. Nonetheless, this focus constrains the transferability of our findings to other age groups and occupational contexts. Future studies could expand to include adolescents, mid-career professionals, or retirees to capture differences in how life stage and social context influence hobby engagement.

Additionally, while we observed interesting nuances in participants’ attitudes, such as ambivalence, where hobbies were valued yet often deprioritized due to time constraints, our study design did not allow us to quantify such patterns across diverse populations. Future research could build on our work through larger-scale, mixed-methods studies that examine how demographic, occupational, and cultural differences shape hobby engagement.

Finally, our study focused primarily on perceptions of a prototype rather than sustained system use. To better assess the viability of a context-aware To-Do app for supporting hobby engagement, future research should include longitudinal deployments. Long-term use of such a system would allow researchers to evaluate user retention and whether such systems genuinely foster consistent hobby engagement, how users adapt to hobby suggestions over time, and what unintended consequences may arise.

\section{Conclusion}
Young adults often face a profound shift in perspective, pressure, and responsibilities during the transition to early adulthood, significantly disrupting their lifestyle. This period frequently leads to disengagement from personally meaningful hobbies, resulting in feelings of loss, frustration, and aimlessness. Through a qualitative study involving interviews and focus groups, we explored how young adults perceive, maintain, or withdraw from hobby practices. Our findings reveal that while structural and psychological barriers, such as time constraints, guilt, and mental exhaustion, push leisure aside, hobbies remain deeply tied to identity, well-being, and resilience. Building on these insights, we propose that context-aware supportive systems can play a vital role in re-engaging this vulnerable group with their hobbies. By aligning suggestions with users’ current emotional, temporal, and social contexts, such tools can lower the barrier to entry, reduce decision fatigue, and reinforce leisure as a legitimate and beneficial part of daily life. Ultimately, integrating personalized, adaptive support into everyday routines offers a promising pathway to restoring meaningful engagement, enhancing mental well-being, and fostering sustainable productivity in early adulthood.

\bibliographystyle{unsrt}

\bibliography{sample-base}

\section{Appendix}
\subsection*{Appendix A: Concept Evaluation}\label{likert}
Participants evaluated the proposed system based on the following questions:
\begin{table}[ht]
\centering
\begin{tabular}{p{3.5cm} p{11.75cm}}
\toprule
\textbf{Category} & \textbf{Question (Do you agree?)} \\
\midrule
Usefulness & “This system would help me engage more consistently with my hobbies.” \\
Ease of Use & “I find the system easy to understand and interact with.” \\
Motivation & “Using this system would motivate me to spend more time on my hobbies.” \\
Relevance \& Enjoyment & “The system feels relevant to my personal interests and enjoyable to use.” \\
Trust & “I would feel comfortable relying on this system to support my hobby engagement.” \\
\bottomrule

\end{tabular}
\end{table}

\subsection*{Appendix B: Prompt Breakdown}\label{prompt-breakdown}
To provide clarity on the prompt design, the following figure illustrates its structural breakdown. The prompt is divided into four integral components: \textbf{Objective, Data Blueprint, Decision Flow}, and \textbf{Response Schema}.
\begin{figure}[ht]
    \centering
    \includegraphics[width=1\linewidth]{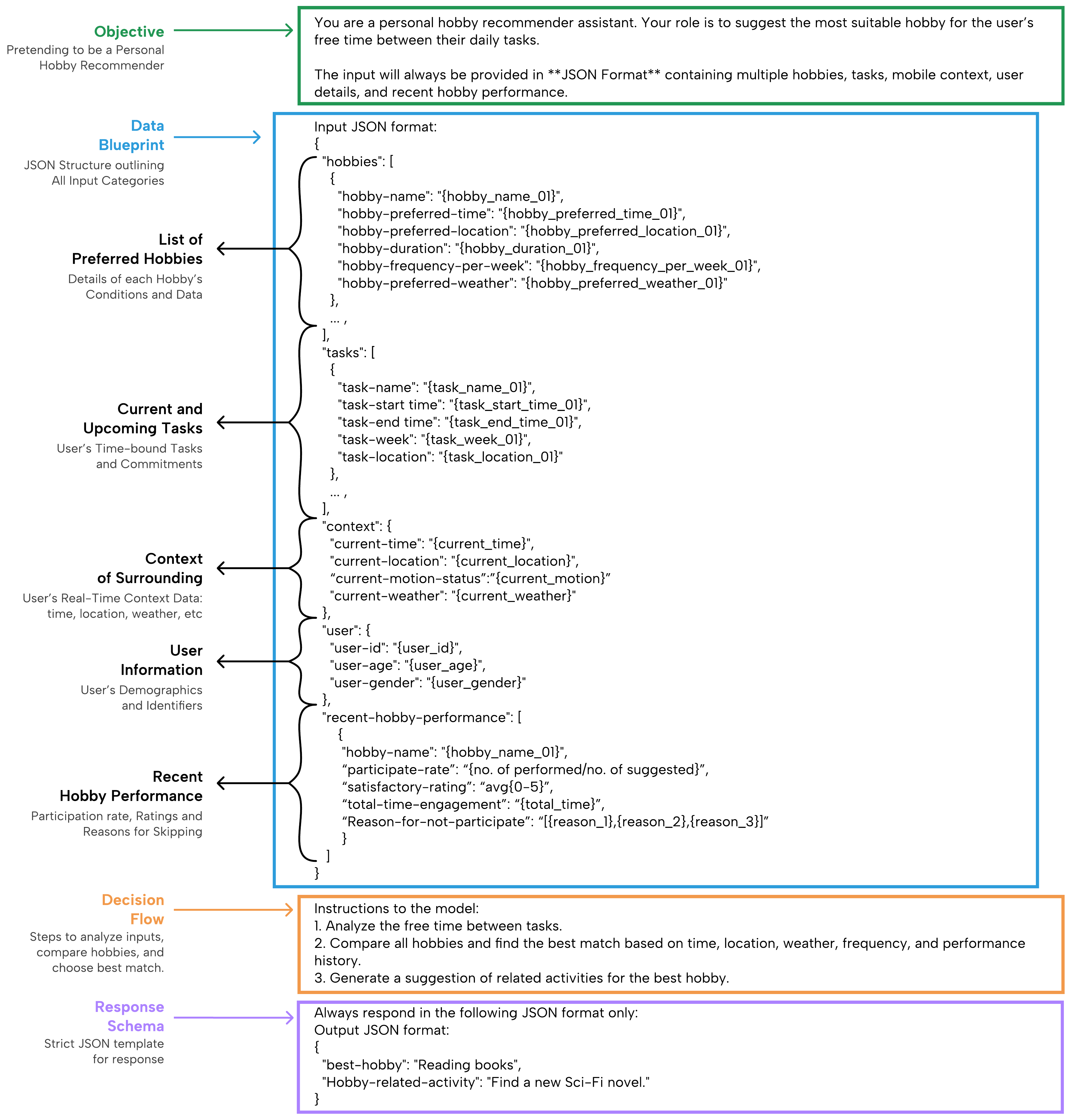}
    \caption{Structural breakdown of the prompt into four integral components: Objective, Data Blueprint, Decision Flow, and Response Schema, highlighting their roles in guiding the assistant’s recommendation process.}
    \Description{In this figure, the complete prompt is broken down, where multiple hobbies, daily tasks, user context, and recent performance history are provided as parameters. The system processes this information to identify the most suitable hobby that fits within the user’s free time, considering temporal constraints, location, and weather conditions. The output is also structured in JSON, containing the recommended hobby along with a list of related activity suggestions that guide the user toward practical ways of engaging in the hobby. }
\end{figure}
\end{document}